# Generating extreme-preserving Actual Meteorological Year weather files (AMYs): an open, quality-controlled method for building performance simulation

Nada Tarkhan[1,*], Christoph Reinhart[1]

[1]*Department of Architecture, Massachusetts Institute of Technology, Cambridge, MA, USA*

*Corresponding author: ntarkhan@mit.edu

**Abstract**

Weather files for actual meteorological years (AMYs) underpin typical and extreme reference years, building energy model calibration, performance monitoring and fault detection, and climate-impact studies, yet assembling them remains a challenge where frequent gaps in the underlying observations may dominate. We present an open method that builds EnergyPlus weather (EPW) files for up to fifteen of the most recent complete years, where the source records allow, from a single site-specific input, a NOAA weather-station number. The method combines NOAA Global Hourly surface observations with historical irradiance from the National Solar Radiation Database (NSRDB) in the Americas and from PVGIS-SARAH-3 or PVGIS-ERA5 elsewhere. Gaps longer than 12 h, most of which are NOAA’s international outages, are filled from the ERA5 reanalysis after correcting for each station’s mean diurnal bias. The method is designed to preserve observed weather extremes, to quantify reconstruction errors and to track reconstructed hours, providing quality-controlled historical inputs for all of these uses, from model calibration against metered data to extreme-preserving building performance assessment. We validated it at twenty airport stations on five continents, all of which yielded fifteen usable years. Against ground measurements at ten U.S. Climate Reference Network sites, the hourly irradiance is timed within 3.4 min on average, whereas assigning satellite snapshots to the hour that contains them shifts it by 28–41 min. For held-out gaps of one to three days, ERA5 filling reduces the dry-bulb temperature error from 3.3–3.6 °C to 0.9 °C and keeps hot and cold peaks within about 1 °C. Design temperatures recomputed from the AMYs differ from the published ASHRAE values by 0.1–0.5 °C on average (mean absolute difference), except for the 50-year minimum. The code base and method are openly available.

**Keywords:** weather files; actual meteorological year; EPW; building performance simulation; solar radiation; NSRDB; PVGIS; data quality

## 1. Introduction

Hourly weather files drive building performance simulation. Most simulations use a reference year such as a typical meteorological year (TMY3 [1]), a test reference year following ISO 15927-4 [2], or one of the TMYx files compiled from global observations [3, 4]; studies of resilience and overheating increasingly add files with embedded extreme events, such as representative meteorological years (RMYs) [5]. Every one of these files is assembled from *actual meteorological years* (AMYs): one complete, gap-free hourly record per calendar year at the site of interest. AMYs are also used directly: to calibrate models against measured energy use, to monitor performance and detect faults during building operation, and to study the response of buildings to specific historical heat waves and cold spells.

Producing an AMY poses several challenges: airport weather stations report temperature, humidity, wind, pressure and clouds but not solar radiation; they have gaps, reports at irregular times and use inconsistent coding conventions for clouds and precipitation. Solar radiation must come from satellite-derived or reanalysis products whose time stamps follow different conventions, and illuminance, sky luminance and longwave radiation have to be modeled. Each of these steps involves choices that change the resulting file. Unfortunately, the choices are rarely documented in enough detail for others to reproduce.

Several tools exist to generate and source AMYs. The diyEPW tool of the Pacific Northwest National Laboratory [6] builds AMY files from the U.S. National Oceanic and Atmospheric Administration (NOAA) ISD-Lite observations by replacing the dry-bulb temperature, dew point, pressure and wind of a TMY file: gaps of up to 6 h are interpolated, gaps of up to 48 h are imputed from the values two weeks before and after, and files with longer gaps are rejected; radiation and the other fields remain those of the corresponding TMY template. The Climate Design Tools of Caltech’s Climate Modeling Alliance (CliMA) [7] offer AMY, typical and future typical meteorological years for a set of cities in EPW, CSV and JSON formats, built from NCEI observations whose missing values are filled by linear interpolation and extrapolation. TMY3 [1], TMYx [3, 4] and ISO 15927-4 [2] define how a reference year is selected from many years rather than how each historical year is assembled. The method presented here builds on this work and adds four elements: historical, same-year satellite irradiance in place of the radiation inherited from a TMY template; explicit alignment of each radiation product to the EPW hour; gap filling chosen by variable and gap length, including a bias-corrected reanalysis for long gaps; and a quality check with replacement of incomplete years and per-hour provenance, for any station in the NOAA archive in the United States and abroad.

A distinguishing feature of the proposed method is that it aims to keep observed extreme events intact in the AMYs, and this aim guides both how the data are sourced and how they are checked. It combines historical radiation with the observed meteorology of the same hours, tests how well its gap filling reconstructs hot and cold peaks, and identifies years whose gaps are too long to reconstruct reliably. It does not select extreme events itself, which is the role of the reference-year method used in the RMY framework [5], but it makes the historical record from which those events are identified more reliable. We refer to this as extreme-preserving AMY sourcing.

Three issues deserve particular care. The first is time alignment: an hour of an EnergyPlus weather (EPW) file represents the interval that ends at its time stamp, while satellite products report half-hourly means, instantaneous snapshots or values labeled at the start of an hour. Filing a value under the wrong hour shifts the daily solar cycles, which moves solar gains between morning and afternoon on east- and west-facing façades. The second is gap filling: the method used for each variable and gap length, and how filled values are flagged. The third is the selection of years: which years are complete enough to use, and what replaces a year that is not.

This paper describes an open method that builds EPW files for up to fifteen of the most recent complete years from a NOAA station number, documents every processing choice, and validates the result against independent references: ground-measured irradiance and longwave radiation at research-grade stations, reanalysis longwave radiation, hold-out tests on real observations, and published ASHRAE design conditions, at twenty airport stations in the United States, Europe, Africa, Asia and Australia. The methodology is introduced below.

# 2. Methodology

## *2.1 Data sources*

**Surface observations:** NOAA’s Integrated Surface Database (ISD, also called Global Hourly) [8, 9] collects synoptic, METAR and special reports from tens of thousands of stations worldwide. The method reads one file per station and year from NOAA’s public archive on Amazon Web Services and the station catalog (isd-history), which gives each station’s coordinates, elevation and period of record. Stations are identified by an eleven-digit number combining the USAF/WMO and WBAN numbers (e.g., 72509014739, Boston Logan).

**Solar radiation in the Americas:** The National Solar Radiation Database (NSRDB) [10] provides satellite-derived irradiance from the Physical Solar Model on a grid of about 4 km; the method uses it wherever the selected product is available (the Americas south of 60°N). The method requests the GOES aggregated version 4 product (1998–2025) as CSV from the NSRDB download API (endpoint nsrdb-GOES-aggregated-v4-0-0-download) in local standard time at hourly resolution with leap days included, with values time-stamped at half past the hour. The same request returns cloud type, precipitable water, aerosol optical depth, surface albedo and solar zenith angle. Each user supplies their own free API key from the National Renewable Energy Laboratory (NREL), now the National Laboratory of the Rockies.

**Solar radiation elsewhere:** The Photovoltaic Geographical Information System (PVGIS) 5.3 [11] provides hourly global, beam and diffuse irradiance on a horizontal plane from the SARAH-3 satellite record [12] (Europe, Africa and parts of Asia) or, where SARAH-3 is unavailable, from the ERA5 reanalysis [13], for 2005–2023. The two products follow different time conventions: a SARAH-3 value is a snapshot at the satellite scan time, typically about ten minutes past the hour (UTC), whereas a PVGIS-ERA5 value is an hourly mean, time-stamped at half past the hour. PVGIS 5.3 ends in 2023 and needs no key.

**Reanalysis for long gaps:** Long gaps in the surface observations are filled from the ERA5 reanalysis [13], read from the copy of its hourly 0.25° surface analyses held by the NSF NCAR Research Data Archive on Amazon Web Services [14]. The method reads 2-m temperature and dew point, sea-level pressure and 10-m wind at the nearest grid point, only for months that contain a long gap. Table 1 summarizes which source supplies each EPW field.

**Table 1.** Sources of the EPW fields.

| EPW field(s) | Source | Processing |
| --- | --- | --- |
| Dry-bulb, dew-point temperature | NOAA ISD (TMP, DEW); ERA5 for long gaps | best-quality report per hour; linear interpolation up to 12 h, bias-corrected ERA5 beyond |
| Relative humidity | derived | from dry-bulb and dew point |
| Station pressure | NOAA ISD (SLP, MA1); ERA5 for long gaps | reduced to station elevation; linear interpolation up to 12 h, bias-corrected ERA5 beyond |
| Wind speed and direction | NOAA ISD (WND); ERA5 for long gaps | calm and variable codes; linear and circular interpolation up to 12 h, ERA5 beyond |
| Total and opaque sky cover | NOAA ISD (GF1, GA1–GA6, METAR text) | oktas to tenths; CAVOK/NSC treated as clear (approximation); cloud-type filling |
| Global, direct, diffuse irradiance | NSRDB (Americas); PVGIS elsewhere | placed at the EPW hour midpoint |
| Extraterrestrial irradiance | derived | solar geometry at the hour midpoint |
| Illuminance, zenith luminance | derived | Perez et al. [15] |

| EPW field(s) | Source | Processing |
| --- | --- | --- |
| Horizontal infrared radiation | derived | Clark–Allen/Walton [16, 17] |
| Precipitable water, aerosol optical depth, albedo | NSRDB | unit conversion; missing outside the Americas |
| Precipitation depth and period | NOAA ISD (AA1–AA4) | reports of 1–6 h only |
| Visibility, ceiling, snow depth | NOAA ISD (VIS, CIG, AJ1) | as reported |

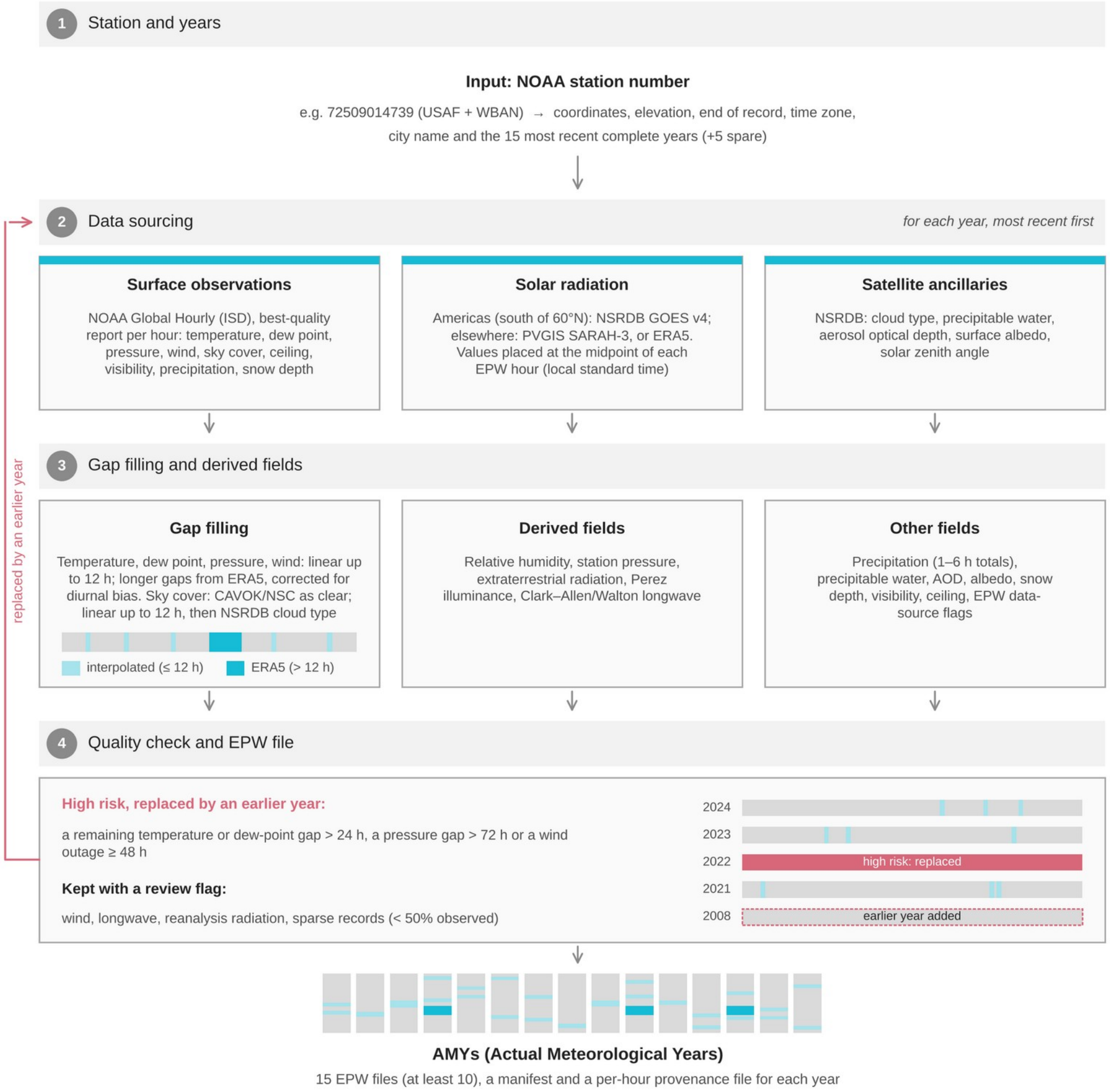

**Figure 1.** Overview of the method. A NOAA station number is the only site-specific input (NSRDB requests also need a free API key); each year is assembled from surface observations, satellite irradiance and satellite ancillary fields, quality-checked, and replaced by an earlier year if its gaps are too long to fill.

## *2.2 Sourcing framework*

The method builds each AMY in four steps (Figure 1): it identifies the station and the years to build; sources the surface observations, solar radiation and satellite ancillary data of each year; fills their gaps and derives the remaining EPW fields; and checks the quality of each year, replacing any year whose gaps are too long to fill by an earlier one.

### *2.3 Station and years*

The station number is looked up in the NOAA catalog to obtain coordinates, elevation and the end of the period of record. The standard time-zone offset (without daylight saving) is determined from the coordinates, and a readable file name is taken from the largest town within 30 km in the same country, using the GeoNames gazetteer [18]. The most recent complete year is the earlier of the previous calendar year, the last year the station record covers 31 December, and the last year of the radiation source. Years are then processed from the most recent backwards until fifteen usable years are assembled—the record length used for RMY generation [5]. Up to five additional earlier years are tried as replacements for years that fail or are flagged as high risk (years with review flags are kept and count toward the fifteen), and at least ten usable years are required, the minimum that ISO 15927-4 sets for constructing a reference year from them [2]. In this study the most recent complete year was 2024 for stations using the NSRDB and 2023 for stations using PVGIS. A year counts as complete when every hour has dry-bulb temperature, dew point, relative humidity, pressure, wind, global, direct and diffuse irradiance and longwave radiation, except that a year in which longwave radiation could not be computed for some hours is kept and flagged REVIEW_LONGWAVE (Table 2); ancillary fields without a source (for example snow depth, or aerosol optical depth outside the Americas) keep their EPW missing codes. All fields are expressed in local standard time without daylight saving. EPW hour $h$ of a day represents the interval from $h - 1$ to $h$, so each hour has a midpoint at $h - 0.5$. Leap years keep 29 February (8784 hours), and the EPW header marks them as leap years. Observations near the start and end of the year are taken from the adjacent UTC year where the time-zone offset requires it.

### *2.4 Temperature, humidity and pressure*

ISD files can contain several reports within an hour. For each UTC hour and each variable, the report with the best NOAA quality code is kept, and codes that NOAA marks as erroneous are rejected [9]. Each report belongs to the hour in which it was made, so a report at 12:51 UTC belongs to the hour 12:00–13:00 and one made exactly at 13:00 to the next hour; among reports with the same quality code, the first in the file is kept. The hours are then shifted to local standard time by the station’s whole-hour offset. Gaps of up to 12 h in dry-bulb temperature, dew point and sea-level pressure are filled by linear interpolation, and hours before the first or after the last observation of the year are extrapolated from the two nearest observations. Relative humidity is the ratio of the vapor pressure, obtained from the dew point $T_{\mathrm{d}}$ (in kelvin) with the approximation $e = 2.53 \times 10^{9} \exp(-5420/T_{\mathrm{d}})$ hPa, to the saturation vapor pressure at the dry-bulb temperature $T$ (in °C), $e_{\mathrm{s}} = 6.112 \exp[17.67\, T/(T + 243.5)]$ hPa, written as a whole percentage. Station pressure is obtained from sea-level pressure (the SLP group, or the altimeter setting in MA1 where SLP is missing or fails quality control) with the hypsometric relation for a standard lapse rate at the station elevation.

### *2.5 Wind and long gaps*

Wind speed and direction come from the WND group. A calm report (wind type C, or zero speed) is written as 0 m/s from 0°. A variable wind (VRB) has a speed but no direction; its direction is imputed from the neighboring hours. Gaps in wind speed are filled by linear interpolation; gaps in direction by interpolation along the shorter arc of the circle (the series is unwrapped before interpolation and wrapped back to 0–360°), so that a change from 350° to 10° passes through north rather than south. Calm and variable hours are reported but are not counted as data outages.

Interpolation cannot recreate the daily cycle that a gap of a day or more removes, and the longest gaps in the NOAA record are often outages of the archive rather than of the station. Gaps of 13 h or more in dry-bulb temperature, dew point, pressure, wind speed and wind direction are therefore filled from ERA5 before the shorter gaps are interpolated. Because ERA5 describes a grid cell of about 25 km rather than the station, each variable $x$ is corrected by the station’s mean difference from ERA5 for the same month $m$ and hour of day $h$:

$$\hat{x}(t) = x_E(t+\ell) + \left\langle x_{obs}(s) - x_E(s+\ell) \right\rangle_{m(t),h(t)} \tag{1}$$

where $x_{\mathrm{E}}$ is the ERA5 value and the mean is taken over the observed hours $s$ of the year with the same month and hour of day as $t$ (over the whole month when fewer than five are available, and no correction when the month has no observed hours). The offset $\ell$ of 0 or 1 h accounts for the labeling of the analyses; it is chosen for each station-year and variable (for wind, from wind speed) as the one with the smaller mean absolute difference from the observations, and the mean in Eq. (1) uses the same offset. The correction also absorbs the difference between sea-level and station pressure and between the 10-m wind of the grid cell and the station anemometer; wind direction is taken from the ERA5 wind components without correction. To keep the AMYs based on observations, a variable is filled from ERA5 only if its gaps of 13 h or more amount to no more than 5% of the hours of the year (438 h, or 439 h in a leap year); otherwise, and whenever ERA5 cannot be reached, the long gaps are left for the quality check. The quality check measures every gap after the ERA5 filling but before any interpolation, so a long gap that ERA5 did not fill counts at its full length; only then are the remaining gaps of a year interpolated like short ones. The 13-h threshold, the same as for sky cover, follows from the hold-out tests in Section 3.3. Filled hours are recorded in the per-hour provenance file.

### *2.6 Sky cover*

ISD reports cloud amounts in oktas, which are converted to tenths at the centers of their ranges (0, 1, 2.5, 4, 5, 6, 7.5, 9.5 and 10 tenths for 0–8 oktas). Total cover is taken from the GF1 group, or otherwise from the largest layer among GA1–GA6. Many airports outside North America report CAVOK (no cloud below 1500 m or the minimum sector altitude, and no cumulonimbus) or NSC (no significant cloud) [19], which ISD stores without cloud groups, so they would read as missing. A report containing CAVOK, NSC, SKC, NCD or CLR and no cloud group is therefore recorded as clear (0 tenths). This is an approximation: CAVOK and NSC allow higher cloud, and CLR and NCD mean only that automated sensors detected none (below about 3.7 km in the U.S.). It is close for opaque cover, to which thin high cloud contributes little, but less so for total cover; its effect is assessed in Section 3.6. Opaque cover is taken from GF1 where reported; stations that report none, including all U.S. stations examined here, use total cover instead.

Gaps in sky cover follow the data-source conventions of TMY3 [1] and the gap-filling rule of ISO 15927-4 [2]. Gaps of up to 12 h are interpolated linearly (flag B). Longer gaps use the NSRDB cloud type of each hour: for every station-year, each cloud type is mapped to the median cover observed at the station during hours of that type (types observed for at least 20 hours; ‘unknown’ is excluded). For gaps of 13–36 h the mapped estimate $\tilde{N}(t)$ is shifted so that it meets the recorded values at both ends of the gap (flag C),

$$N(t) = \tilde{N}(t) + (1-w)[N_L - \tilde{N}_L] + w[N_R - \tilde{N}_R], w = \frac{t - t_L}{t_R - t_L} \tag{2}$$

where $N_{\mathrm{L}}$ and $N_{\mathrm{R}}$ are the recorded covers before and after the gap. Longer gaps take the estimate directly (flag E). The two thresholds were set from the hold-out tests shown in the results. Filled hours are clipped to 0–10 and rounded to whole tenths, recorded values are never changed, and the flags are written to the EPW data-source string. Where no cloud type is available (outside the Americas, or for cloud types observed for fewer than 20 hours), only the linear step applies: longer gaps are left missing, and the longwave calculation uses 5 tenths for them (Section 2.8). A gap at the start or end of the year, with a recorded value on one side only, takes the estimate directly.

## *2.7 Solar radiation and its timing*

The three radiation products follow different time conventions, and each is aligned according to its own.

**NSRDB (half-hour samples).** The hourly NSRDB values requested in local standard time carry time stamps at *HH*:30, the midpoint of the hour from *HH*:00 to *HH*+1:00. Each value is therefore assigned to that hour (EPW hour *HH*+1) without any further shift, and the solar zenith angle of the same time stamp is kept for the illuminance and extraterrestrial calculations. A request whose site time zone differs from the station’s standard offset is rejected rather than merged.

**PVGIS-SARAH-3 (snapshots).** SARAH-3 values are snapshots at times $t_i$ that do not coincide with hour midpoints. Filing a snapshot taken at *HH*:10 under the hour *HH*:00–*HH*+1:00 samples every hour 20 min early, which shifts the daily cycle about 20 min late. Instead, the solar position is computed at the snapshot times and at the hour midpoints $t_m$ [20], and the beam and diffuse clearness indices are interpolated in time:

$$k_b(t_i)=\frac{B_h(t_i)}{E_0 \cos\theta(t_i)}, k_b(t_m)=(1-w)k_b(t_i)+w k_b(t_{i+1}) \tag{3}$$

$$B_h(t_m)=k_b(t_m)E_0 \cos\theta(t_m), DNI(t_m)=\frac{B_h(t_m)}{\cos\theta(t_m)} \tag{4}$$

where $B_h$ is the beam irradiance on the horizontal, $E_0$ the extraterrestrial irradiance, $\theta$ the solar zenith angle and $w = (t_m - t_i)/(t_{i+1} - t_i)$; the diffuse irradiance is treated in the same way and the global irradiance is their sum. Snapshots with $\cos \theta \leq 0.05$ (the sun lower than about 3°) give no reliable clearness index; the other snapshot’s index is then used, or the irradiance itself is interpolated if neither is usable. Hours whose midpoint has the sun below the horizon are set to zero, and direct normal irradiance is computed only for a sun at least 2° high and is zero below; in those few hours the beam irradiance still counts toward the global irradiance, so global, direct and diffuse values do not close exactly. Snapshots at the start and end of the year are taken from the adjacent UTC year. Because the geometry is evaluated at the midpoint, the same procedure handles any snapshot minute. Moving a snapshot to the midpoint corrects its timing but does not make it an hourly mean: when clouds change within the hour, the value at the midpoint can differ from the hourly integral. The snapshot times are read from each record’s own time stamps rather than assumed, and all PVGIS data used in this study were retrieved in November 2026.

**PVGIS-ERA5 (hourly means).** PVGIS-ERA5 values are hourly means stamped at *HH*:30, the midpoint of the hour they average. Applied to them, the interpolation above has $w = 0$ and returns each value unchanged, so they are assigned to their own hour exactly as the NSRDB values are; a clear-day check applied to the AMYs of Tokyo, whose radiation comes from PVGIS-ERA5, centers them within 1 min of solar noon. In time zones with half-hour offsets, such as +05:30, the hour midpoint falls halfway between two PVGIS-ERA5 values and the interpolation averages them; such stations are supported from a later version of the code.

**Extraterrestrial radiation.** The extraterrestrial normal irradiance is

$$E_0 = 1367 \left[ 1 + 0.033 \cos \frac{2\pi n}{365.25} \right] W/m^2 \tag{5}$$

with $n$ the day of the year; the horizontal value is $E_0 \cos \theta$ at the hour midpoint, and the normal value is set to zero when the sun is below the horizon. Radiation years with missing hours, values outside 0–1600 $W/m^2$ or an implausibly small annual total are rejected. EPW radiation fields store hourly energy ($Wh/m^2$), taken here as the irradiance at the hour midpoint ($W/m^2$) times one hour.

## *2.8 Illuminance, longwave radiation and other fields*

Global, direct and diffuse illuminance and zenith luminance follow the Perez model [15], with the sky clearness and brightness computed from the hourly irradiance and the zenith angle of the same hour, the relative air mass of Kasten and Young [21] and the precipitable water estimated from the dew point in °C, $W = \exp(0.07\, T_d - 0.075)$ cm. Zenith luminance is capped at 9998 $cd/m^2$ because 9999 is the EPW missing code. Horizontal infrared radiation follows the Clark–Allen correlation with the Walton cloud correction [16, 17], the default model in EnergyPlus [22]:

$$IR = \varepsilon_{sky} \sigma T^4, \varepsilon_{sky} = \left[ 0.787 + 0.764 \ln \frac{T_d}{273} \right] \left( 1 + 0.0224 N - 0.0035 N^2 + 0.00028 N^3 \right) \tag{6}$$

where $T$ and $T_d$ are the dry-bulb and dew-point temperatures in kelvin, $N$ the opaque sky cover in tenths and $\sigma$ the Stefan–Boltzmann constant; hours with no sky-cover data use 5 tenths. Writing this value into the file gives every simulation tool the same longwave input that EnergyPlus would otherwise compute internally.

Precipitation is taken from ISD accumulation groups (AA1–AA4) covering 1–6 h, preferring the shortest period available in each hour; the amount is written to the liquid precipitation depth and the period to the precipitation quantity field. Totals over longer periods are not used, because they overlap the shorter reports (the same rain would be counted again) and 12- and 24-h synoptic totals contain decoding errors at some stations. Precipitable water (converted from cm to mm), aerosol optical depth and albedo come from the NSRDB; snow depth, visibility and ceiling height from ISD. Fields without a source are written with their EPW missing codes.

## *2.9 Quality check and year replacement*

Each year receives a quality flag (Table 2). Gaps are measured after the ERA5 filling but before interpolation, so that interpolation does not hide them. A year is flagged high risk if it has a remaining gap of more than 24 h in dry-bulb temperature or dew point, more than 72 h in pressure, or a wind outage of 48 h or more. Wind outages count only hours with no report at all, not calm or variable hours, which have no direction by definition. High-risk years are moved to a separate folder for inspection and replaced by an earlier year. Review flags mark years that are kept but deserve attention. A year in which fewer than half of the dry-bulb hours are observed, typically at a station that reports only every 3 h, has no long gap but is mostly interpolated, and is flagged REVIEW_SPARSE. The 50% cutoff is a conservative screening threshold, not a value derived from the testing. The share of observed hours is written into the EPW header, so that the steps that later build typical and representative years can prefer hourly years. A manifest lists every year tried, with its flag, the counts of missing, interpolated and estimated hours, and the longest gap of each variable before and after the ERA5 filling. A separate provenance file records how each filled value was obtained.

**Table 2.** Quality flags of a year.

| Flag | Condition | Year used? |
| --- | --- | --- |
| GOOD | none of the conditions below | yes |
| REVIEW_WIND | wind outage of 6–47 h, wind extrapolated at the start or end of the year, or wind speed clipped | yes |
| REVIEW_LONGWAVE | longwave could not be computed for some hours | yes |
| REVIEW_REANALYSIS_SOLAR | radiation from ERA5 rather than satellite observations | yes |
| REVIEW_SPARSE | fewer than 50% of dry-bulb hours observed (e.g., reports every 3 h) | yes |
| HIGH_RISK | dry-bulb or dew-point gap > 24 h, or pressure gap > 72 h | no: replaced |
| HIGH_RISK_WIND | wind outage ≥ 48 h, or wind still missing after filling | no: replaced |

### *2.10 Implementation*

The method is implemented as a Python module (numpy, pandas, requests, timezonefinder and geonamescache, with h5py, fsspec and s3fs to read ERA5) with a command-line interface and a Google Colab notebook in which the user enters only the station number and an NREL key. Downloads are cached, the key and email are removed from every saved report, and a run stops early if the first three years all fail. Building fifteen years takes from a few minutes to about a quarter of an hour, dominated by the downloads; the ERA5 months a station needs (for non-U.S. stations) are downloaded in parallel and cached.

## 3. Results

The method was validated against references that it does not use: ground-measured irradiance (Section 3.2), held-out observations (3.3), ground-measured and reanalysis longwave radiation (3.4) and published ASHRAE design conditions (3.5). Section 3.6 examines the issues specific to stations outside North America.

### *3.1 Stations and year selection*

Twenty airport stations spanning a range of climates were used: ten in the U.S. (Boston, Chicago, Washington Dulles, Las Vegas (New Mexico), Los Angeles, Phoenix, San Francisco, Seattle, New York and Houston) and ten in Europe, Africa, Asia and Australia (London, Paris, Madrid, Cairo, Nairobi, Dubai, Beijing, Tokyo, Singapore and Sydney). Together they span hot-arid, hot-humid, marine, Mediterranean, continental, tropical and highland climates. The most recent complete year was set by the radiation source: 2024 for the U.S. stations (NSRDB) and 2023 for the international stations (PVGIS). All ten U.S. stations used 2010–2024, with ERA5 needed in only 8 of the 150 station-years, mainly at Las Vegas (New Mexico), a smaller station whose years 2021–2024 would otherwise have been replaced. The international stations share a 56–57 h gap in February 2021, an outage of NOAA’s international data feed; without ERA5, 2021 was replaced at all ten, and with it, nine used 2009–2023. Nairobi, with gaps of up to 452 h in most years, had two years replaced (2019 and 2021) and used 2007–2023; every station thus obtained fifteen usable years. Across all 302 station-years tried, ERA5 was used in 32 and supplied only 0.1% of the dry-bulb temperatures of the selected years. Appendix A lists each station’s NOAA number, radiation source and years used.

### *3.2 Solar radiation and timing against ground measurements*

The U.S. Climate Reference Network (USCRN) [23] measures global horizontal irradiance at research-grade sites and reports quality-controlled hourly means. For each of the ten U.S. cities, the nearest USCRN station not already assigned to another city was used (77–202 km from the airports). For 2022 and 2023, the NSRDB GOES v4 irradiance of the grid cell containing each USCRN station (at most 2.4 km away) was read from the public NSRDB archive [24] and assigned to hours in three ways: (A) using the *HH*:30 values; (B) the snapshot method applied to the *HH*:00 values only, a U.S. proxy test of the SARAH-3 alignment that is stricter than PVGIS itself, because these snapshots are 30 min rather than about 20 min from the midpoint; and (C) the direct assignment of the *HH*:00 snapshot to the hour that contains it. Hours with ground or satellite irradiance above 5 $W/m^2$ and a valid USCRN flag were compared. Timing was measured as the difference between the irradiance-weighted mean time (centroid) of the satellite and ground series on clear days, defined as the 30% of days with the highest measured totals in each month. A comparable ground validation of the PVGIS step outside the Americas could not be carried out in this study.

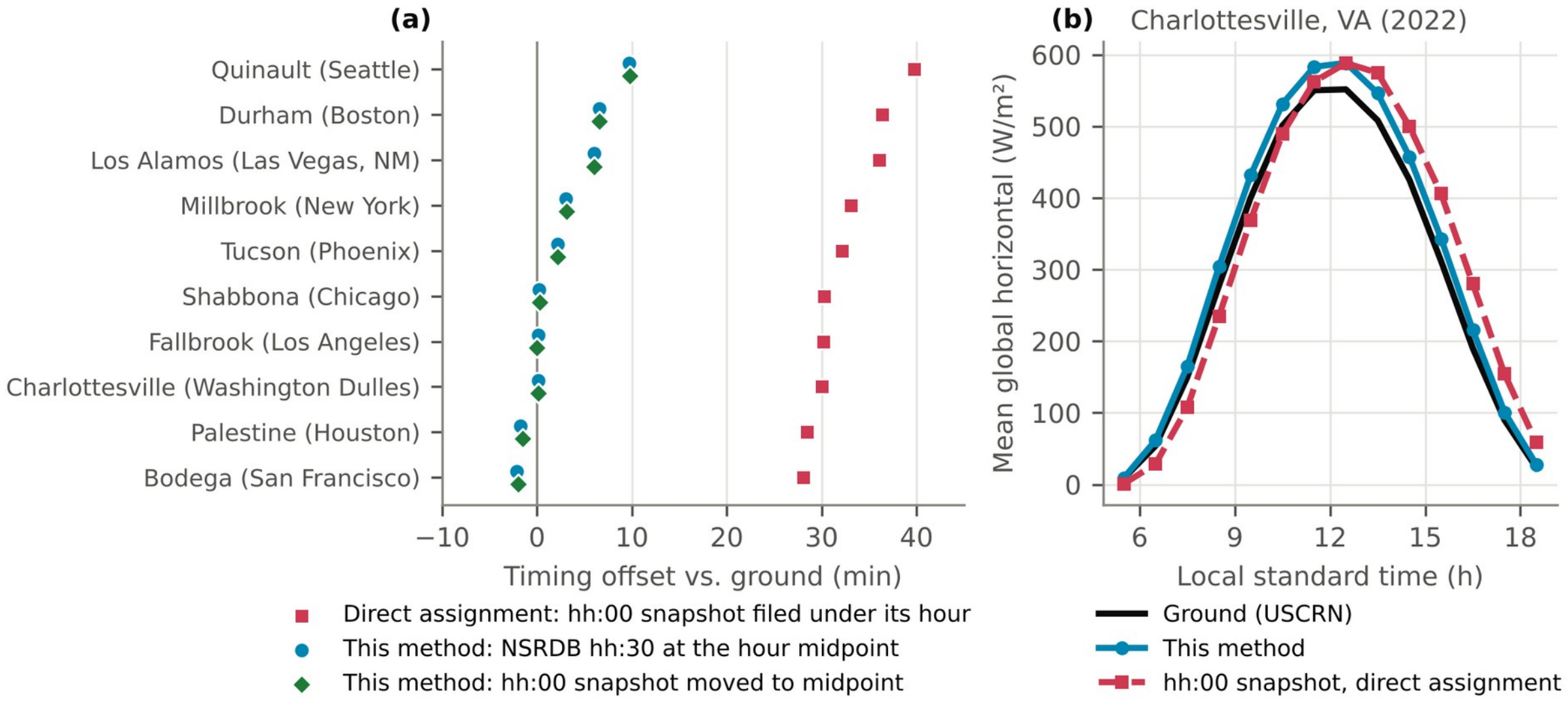

**Figure 2.** Timing of hourly global horizontal irradiance against USCRN ground measurements, 2022–2023. (a) Clear-day timing offset at each USCRN station (two-year mean; city in brackets) for the method and for assigning each satellite snapshot to the hour that contains it. (b) Mean diurnal profile at Charlottesville, Virginia, 2022.

The method places the irradiance within 3.4 min of the ground measurements on average over the twenty station-years (3.2 min for the two-year means in Table 3), and the snapshot interpolation reproduces this to within 0.2 min at every station (Fig. 2a). Direct assignment delays the daily cycle by 28–41 min in individual years, underestimating morning and overestimating afternoon irradiance (Fig. 2b), and raises the hourly normalized RMSE from 24% to 32%. The largest offsets occur at the cloudiest and most mountainous sites (Quinault, Durham and Los Alamos), where few clear days define the centroid. As an end-to-end check, the clear-day irradiance of the ten U.S. AMYs for 2022 is centered within 2.0 min of solar noon. Because the USCRN sites are not at the airports, this validates the timing and the satellite product, not the radiation of each airport-year. The hourly correlation between satellite and ground irradiance is 0.93–0.99. The NSRDB irradiance exceeds the ground measurements by 4–17% of the mean at nine stations and by 25–33% at Quinault, a coastal rain-forest site where satellite cloud retrievals are hardest. This bias comes from the radiation source, not from the method, which does not alter the NSRDB values.

**Table 3.** Hourly global horizontal irradiance against USCRN ground measurements (daytime hours, 2022–2023 averaged). nMBE and nRMSE are normalized by the mean measured irradiance; timing is the clear-day centroid offset (positive: satellite later). A: this method; B: snapshot moved to the midpoint; C: direct snapshot assignment.

| USCRN station (city) | Mean ($W/m^2$) | r | nMBE (%) | nRMSE A (%) | nRMSE C (%) | Timing A (min) | Timing B (min) | Timing C (min) |
| --- | --- | --- | --- | --- | --- | --- | --- | --- |
| Bodega, CA (San Francisco) | 351 | 0.96 | +14 | 27 | 32 | −2.1 | −2.0 | +28.0 |
| Charlottesville, VA (Washington Dulles) | 334 | 0.98 | +7 | 17 | 27 | +0.2 | +0.1 | +30.0 |
| Durham, NH (Boston) | 303 | 0.98 | +9 | 22 | 31 | +6.5 | +6.6 | +36.4 |
| Fallbrook, CA (Los Angeles) | 402 | 0.99 | +12 | 17 | 25 | +0.1 | 0.0 | +30.2 |
| Los Alamos, NM (Las Vegas, NM) | 381 | 0.93 | +14 | 32 | 40 | +6.0 | +6.1 | +36.1 |
| Millbrook, NY (New York) | 308 | 0.97 | +8 | 21 | 30 | +3.0 | +3.1 | +33.1 |
| Palestine, TX (Houston) | 365 | 0.98 | +13 | 21 | 28 | −1.7 | −1.5 | +28.5 |
| Quinault, WA (Seattle) | 222 | 0.94 | +29 | 48 | 55 | +9.7 | +9.8 | +39.8 |
| Shabbona, IL (Chicago) | 313 | 0.98 | +5 | 20 | 28 | +0.2 | +0.3 | +30.3 |
| Tucson, AZ (Phoenix) | 446 | 0.98 | +9 | 16 | 25 | +2.2 | +2.2 | +32.1 |

### *3.3 Gap filling: hold-out tests*

At all twenty stations and for 2022, real observations were hidden in gaps of 1–24 h, at up to 150 non-overlapping positions per gap length and station where the gap and its two neighboring hours were observed, filled with the functions of the method, and compared with the hidden values. Sky cover was tested at the ten U.S. stations, where the NSRDB cloud type is available, for gaps of 2–47 h, against two alternatives: linear interpolation only (the method used outside the Americas) and the cloud-type estimate only. In the ERA5 tests (Table 4), the station bias was always fitted without the hidden hours; for temperature and dew point, the 0- or 1-h offset was selected from all observed hours of the test months. These samples also set the 12-h and 36-h sky-cover thresholds and the 13-h ERA5 threshold, so they are threshold-selection tests rather than independent validation.

Interpolation is unbiased (mean signed errors within 0.12 °C for temperature and 0.05 °C for dew point), but its error grows with gap length (Fig. 3). For dry-bulb temperature it rises from 0.46 °C at 1 h to 3.40 °C at 24 h (3.32 °C in the separate test sample of Table 4), so years with gaps longer than 24 h are flagged as high risk, since a day-long gap can hide a heat wave or cold spell. For sky cover, blending in the satellite cloud type keeps the timing of cloud events through long gaps and lowers the error by 12% at 24 h. ERA5 filling, by contrast, keeps the temperature MAE near 0.9 °C over the tested 24–72 h gaps (Table 4), against 3.62 °C for interpolation at 72 h. It is also about ten times more accurate for pressure and halves the wind errors. ERA5 already outperforms interpolation for temperature at 12 h (0.88 against 2.13 °C), so the method uses it for gaps from 13 h.

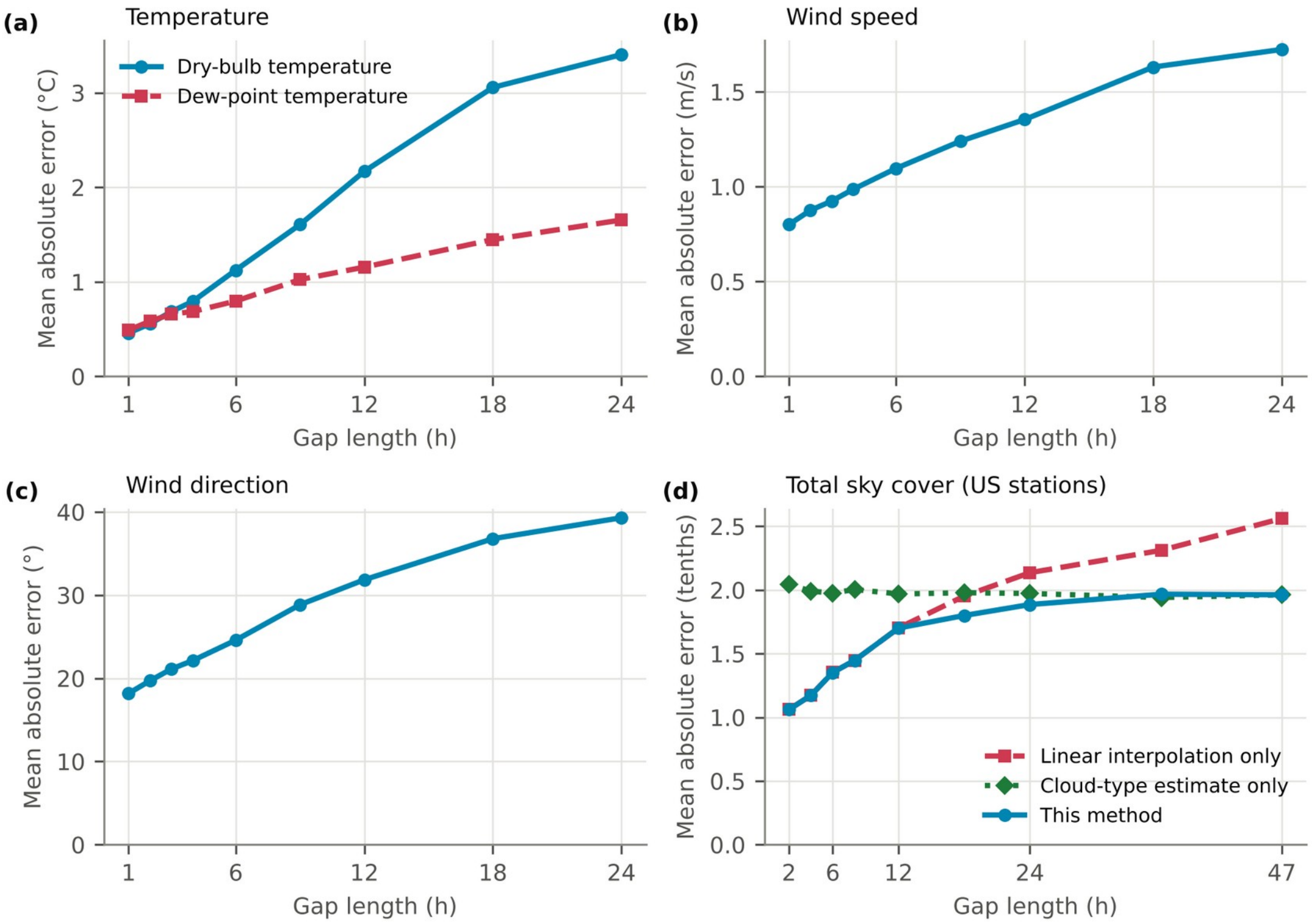

**Figure 3.** Mean absolute error of the gap filling against held-out observations, by gap length: (a–c) linearly or circularly interpolated variables at twenty stations (2022); (d) total sky cover at the ten U.S. stations for the method and two alternatives.

**Table 4.** Mean absolute error of the ERA5 filling (E) and of interpolation (I) against held-out observations, by gap length (2022; temperature and dew point at twenty stations, pressure and wind at six).

| Gap (h) | Dry bulb E / I (°C) | Dew point E / I (°C) | Pressure E / I (hPa) | Wind speed E / I (m/s) | Wind dir. E / I (°) |
|---|---|---|---|---|---|
| 6 | 0.88 / 1.07 | 1.16 / 0.82 | – | – | – |
| 12 | 0.88 / 2.13 | 1.15 / 1.14 | – | – | – |
| 24 | 0.89 / 3.32 | 1.18 / 1.68 | 0.31 / 2.04 | 1.03 / 1.61 | 28 / 49 |
| 48 | 0.92 / 3.50 | 1.19 / 2.21 | 0.39 / 2.89 | 1.04 / 1.53 | 33 / 53 |
| 72 | 0.91 / 3.62 | 1.18 / 2.60 | 0.34 / 3.61 | 1.00 / 1.94 | 32 / 64 |

Randomly placed gaps rarely fall on the extremes that matter most for RMYs. Gaps of 24, 48 and 72 h were therefore also centered on the hottest and on the coldest hour of each of the four test months at every station. Of the 80 candidate gaps for each combination of peak type and gap length, the 59–68 whose hours and two neighboring hours were observed were used. Linear interpolation, which joins the values at the ends of the gap, misses the peak by 3.3–11.5 °C for hot peaks and 2.8–8.7 °C for cold troughs (mean peak errors, all of one sign). The errors are smallest for 48-h gaps, whose ends fall at the same time of day as the peak, and largest for 72-h gaps. The ERA5 filling keeps the peaks to within about 1 °C, but damps them slightly: hot peaks come out 1.1 °C too low and cold troughs 0.6–0.9 °C too mild, the smoothing expected of a 25-km grid cell.

Preserving recorded extremes is a central goal. At Seattle-Tacoma, the 2021 AMY reproduces the June 2021 Pacific Northwest heat dome (24 June–1 July) exactly: no hour of the event was missing, so none was filled, and the highest hourly observation (41.7 °C on 28 June), the 45 hours at or above 30 °C and the 249 degree-hours above 30 °C are those observed. This shows that the processing preserves a fully observed event; reconstruction accuracy is tested by the extreme-centered gaps above.

A station that reports only every few hours has no long gaps, so a check on gap length does not catch it, even though most of its hours are missing. Karachi (Pakistan), an extra case study outside the twenty validation stations, has reported every 3 h since 2019, so only a third of its hours are observed. To measure the effect, the nearly complete 2018 record was thinned to 3-hourly reports and filled again. Daily maxima were nearly preserved, but daily minima came out 1.3 °C too warm on average, because the coldest hour, near dawn, falls between reports. The annual maximum of 45.0 °C was kept, but the hours at or above 40 °C fell from 60 to 45. Heat waves were affected too: only two of the seven events found with Karachi's RMY thresholds were unchanged. Sparse years are therefore flagged (Table 2). When reference years are built from the AMYs, sparse years are left out of event detection, and hourly years are preferred for the typical months.

### *3.4 Longwave radiation against ground measurements and ERA5*

Downward longwave radiation is measured at few sites, so the values computed with Eq. (6) from each station’s temperature, dew point and opaque sky cover were compared first with ground measurements and then, to cover all twenty stations, with ERA5. At the seven stations of NOAA’s Surface Radiation Budget Network (SURFRAD) [25], inputs came from the nearest NOAA airport (1–42 km away) and were compared with quality-controlled pyrgeometer measurements on every third day of 2023 (19,878 hours). The computed values are 9 $W/m^2$ above the measurements on average (station means −3 to +21 $W/m^2$; RMSE 25 $W/m^2$; Table 5): 11 $W/m^2$ in clear and 2 $W/m^2$ in overcast hours. The bias therefore lies mainly in the clear-sky part of the correlation; part of it may come from airport ceilometers, which miss cloud above about 3.7 km and so report some cloudy hours as clear. Evaluated on the same hours, the Dilley–O’Brien clear-sky model [26] has a larger bias (−12.5 $W/m^2$) but a similar RMSE (23.8 against 24.9 $W/m^2$); the Clark–Allen correlation was kept because EnergyPlus uses it.

For 2022, the computed values were also compared at all twenty stations with the ERA5 downward longwave flux of the nearest grid cell [13, 14], a model rather than a measurement but available everywhere. They exceed ERA5 by 23 $W/m^2$ on average (station means 8–44 $W/m^2$; RMSE 32 $W/m^2$; Table 6), about 14 $W/m^2$ more than the bias against the ground measurements. Because the two comparisons cover different sites and years, they do not establish the sign of ERA5’s own bias. Hourly correlations are 0.76–0.95 outside the tropics but low at Nairobi and Singapore, where longwave radiation varies little from hour to hour. Because EnergyPlus applies the same correlation whenever an EPW lacks longwave data, these differences concern its default model rather than the processing of the AMYs.

**Table 5.** Horizontal infrared radiation from the method against SURFRAD ground measurements (2023, every third day). Inputs from the nearest NOAA airport station. Clear: total cover ≤ 2 tenths; overcast: ≥ 8 tenths.

| SURFRAD station | Airport (distance) | Hours | Measured mean ($W/m^2$) | Bias ($W/m^2$) | RMSE ($W/m^2$) | Bias clear | Bias overcast |
|---|---|---|---|---|---|---|---|
| Bondville, IL | Champaign (9 km) | 2,907 | 323 | +4 | 20 | +6 | 0 |
| Table Mountain, CO | Boulder (10 km) | 2,881 | 289 | +14 | 24 | +18 | +2 |
| Desert Rock, NV | Desert Rock (1 km) | 2,680 | 305 | +21 | 29 | +22 | +11 |
| Fort Peck, MT | Wolf Point (42 km) | 2,915 | 288 | +2 | 24 | +3 | 0 |
| Goodwin Creek, MS | Oxford (33 km) | 2,692 | 351 | −3 | 22 | −2 | −3 |
| Penn State, PA | University Park (16 km) | 2,897 | 319 | +7 | 24 | +10 | −1 |
| Sioux Falls, SD | Sioux Falls (20 km) | 2,906 | 301 | +16 | 31 | +11 | +8 |

**Table 6.** Horizontal infrared radiation from the method against ERA5 (2022, all hours). Clear: total cover ≤ 2 tenths; overcast: ≥ 8 tenths.

| Station | ERA5 mean ($W/m^2$) | Bias ($W/m^2$) | RMSE ($W/m^2$) | r | Bias clear | Bias overcast |
|---|---|---|---|---|---|---|
| Boston | 310 | +21 | 32 | 0.92 | +20 | +16 |
| Chicago | 307 | +21 | 32 | 0.93 | +19 | +20 |
| Washington Dulles | 320 | +21 | 32 | 0.93 | +11 | +23 |
| Las Vegas, NM | 266 | +30 | 38 | 0.90 | +30 | +31 |
| Los Angeles | 322 | +34 | 40 | 0.84 | +31 | +43 |
| Phoenix | 334 | +44 | 49 | 0.95 | +37 | +57 |
| San Francisco | 309 | +28 | 36 | 0.76 | +26 | +32 |
| Seattle | 314 | +17 | 27 | 0.83 | +17 | +16 |
| New York | 316 | +22 | 33 | 0.93 | +24 | +19 |
| Houston | 368 | +16 | 28 | 0.92 | +17 | +17 |
| London | 318 | +8 | 24 | 0.85 | +5 | +14 |
| Paris | 321 | +16 | 27 | 0.85 | +16 | +14 |
| Madrid | 315 | +27 | 36 | 0.87 | +25 | +27 |
| Cairo | 335 | +32 | 36 | 0.92 | +28 | +48 |
| Nairobi | 355 | +21 | 31 | 0.54 | +9 | +26 |
| Dubai | 380 | +24 | 31 | 0.88 | +24 | +40 |
| Beijing | 301 | +10 | 27 | 0.95 | +11 | +7 |
| Tokyo | 342 | +22 | 32 | 0.92 | +12 | +20 |
| Singapore | 425 | +23 | 29 | 0.01 | – | +26 |
| Sydney | 344 | +19 | 27 | 0.86 | +14 | +22 |

### *3.5 Design conditions against ASHRAE*

Climatic design conditions summarize the tails of the temperature, humidity and wind distributions, so they test whether a set of AMYs reproduces a station’s climate, not only its typical hours. For the twenty stations, the ASHRAE Handbook definitions [27] (annual percentiles of the pooled hours, mean coincident values, coldest and hottest months, and Gumbel return periods of the annual extremes) were applied to the observations of the years selected earlier, processed as in the method, and compared with the ASHRAE 2025 values distributed with the TMYx files of the same stations [4].

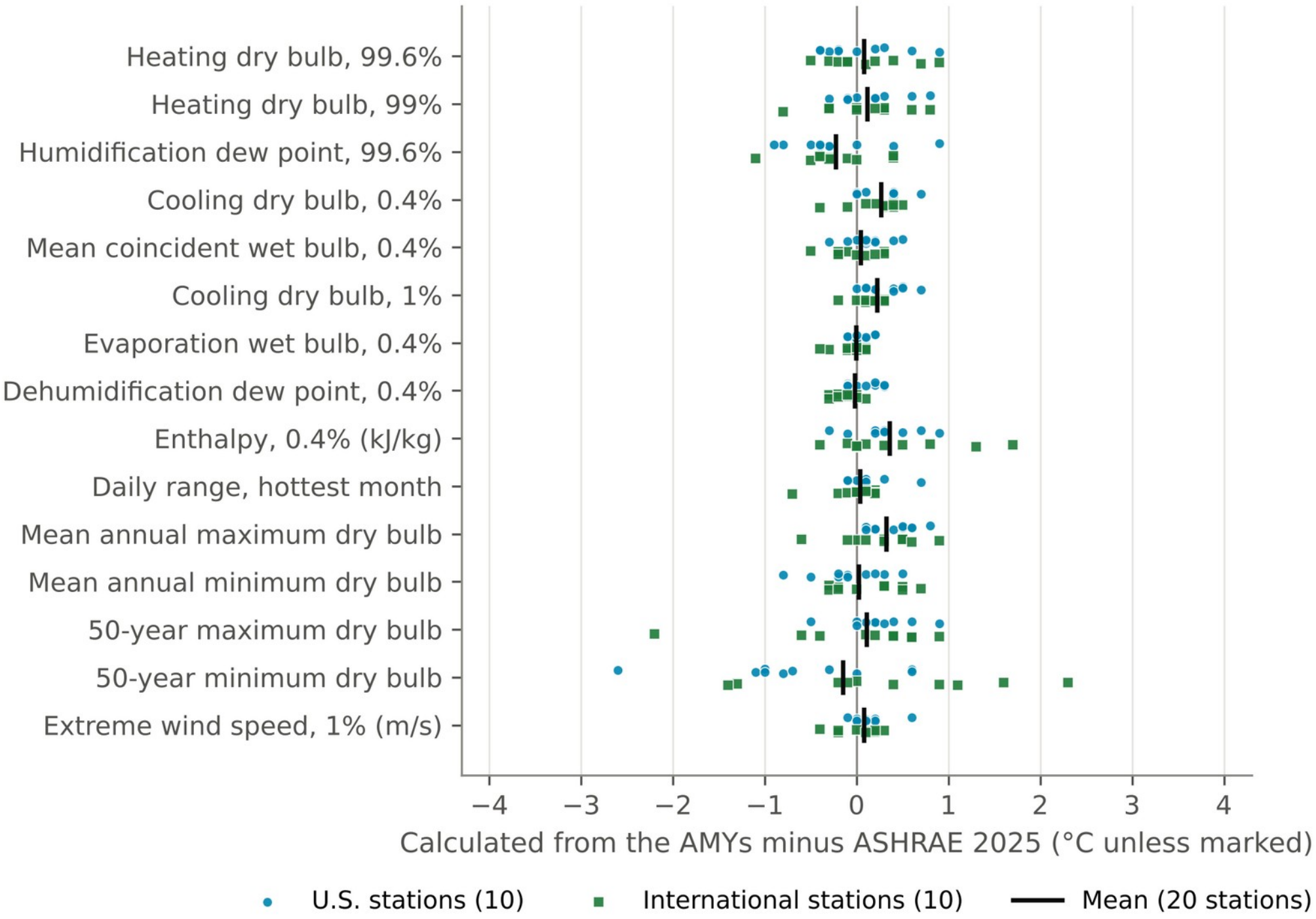

**Figure 4.** Design conditions calculated from the AMYs minus the published ASHRAE values for twenty stations. Circles: U.S. stations; squares: international stations; bars: signed mean difference across stations.

Across stations, the mean absolute difference from ASHRAE is 0.1–0.5 °C for every design temperature except the 50-year minimum (0.9 °C), 0.4 kJ/kg for enthalpy and 0.2 m/s for wind speed, with similar agreement at U.S. and international stations. The signed mean differences plotted in Fig. 4, in which station errors can cancel, are within ±0.3 °C. Fifteen recent years need not reproduce the Handbook’s longer and earlier reference period, least of all for 50-year return levels; cooling design temperatures are 0.2 °C warmer on average, consistent with the more recent period of the AMYs. The 50-year minimum, extrapolated from only fifteen annual minima, differs most, and its two largest differences show how single events dominate it. Houston’s value is 2.6 °C colder than ASHRAE’s because its fifteen years include three severe cold outbreaks, among them −10.6 °C during Winter Storm Uri in February 2021. Madrid’s is 2.3 °C warmer despite including the coldest hour of the period (−10.0 °C during storm Filomena in January 2021): filling the February 2021 outage from ERA5 retained the 2021 record that contains this event, and the difference reflects the shorter, more recent period.

### *3.6 International stations: clear-sky reports, precipitation and radiation timing*

Three issues arise mainly outside North America (Table 7). First, most airports outside North America report CAVOK or NSC when there is no significant cloud, and NOAA stores these reports without cloud data. Read as missing, they left up to 6,500 hours of sky cover missing in 2022 (Beijing), and those hours were filled from neighboring cloudy hours. Treating these reports as clear restores most of the missing hours and corrects the inflated mean cover (2.9 to 0.8 tenths at Beijing). This is an approximation, since ERA5 [13] shows some high cloud at these hours, so the rule slightly understates total cover. Its effect on longwave radiation, however, is at most 4.6% (about 14 $W/m^2$).

Second, many stations report precipitation as overlapping multi-hour totals, which count the same rain more than once, so only reports covering 1–6 h are used; this removes most, though not all, of the overlap. The same rule, however, removes most of the genuine rain at Nairobi, which reports mainly 24-h totals. Annual precipitation should therefore be used with caution except at stations with hourly reports, such as U.S. airports, where the rule changes annual totals by less than 7%; this shows the effect of the rule, not the accuracy of the totals. Third, the radiation timing problem first appeared at Cairo. In an RMY from the initial version of the method, the clear-day irradiance was centered 21 min after solar noon because the PVGIS snapshots had been filed under the hour that contains them; the snapshot-to-midpoint interpolation (Section 2.7) corrects it.

**Table 7.** Effect of recognizing clear-sky METAR reports and of using precipitation reports of 1–6 h only, at the ten international stations (2022). Before: treating CAVOK reports as missing and using all accumulation reports. Tokyo’s 2022 record contains no precipitation reports (–).

| Station | CAVOK/NSC share of METARs | Missing cover (h) before | Missing cover (h) after | Mean cover before | Mean cover after | Precip. (mm) before | Precip. (mm) after |
| --- | --- | --- | --- | --- | --- | --- | --- |
| London | 52% | 43 | 32 | 4.4 | 4.4 | 662 | 451 |
| Paris | 52% | 1137 | 143 | 6.9 | 6.1 | 900 | 900 |
| Madrid | 63% | 361 | 49 | 4.5 | 4.4 | 376 | 368 |
| Cairo | 66% | 3979 | 66 | 3.6 | 2.0 | 354 | 47 |
| Nairobi | 7% | 951 | 551 | 7.4 | 7.0 | 595 | 111 |
| Dubai | 90% | 5848 | 108 | 1.8 | 0.6 | 28 | 28 |
| Beijing | 90% | 6517 | 46 | 2.9 | 0.8 | 1206 | 1172 |
| Tokyo | 8% | 581 | 41 | 7.2 | 6.7 | – | – |
| Singapore | 0% | 44 | 44 | 9.2 | 9.2 | 3650 | 3177 |
| Sydney | 30% | 1605 | 53 | 6.8 | 5.6 | 1897 | 1668 |

## 4. Discussion and limitations

For extreme-preserving sourcing, the validation supports three statements: fully observed extremes pass through the method unchanged (the Seattle heat dome); long gaps over extremes are reconstructed far better from ERA5 than by interpolation, although peaks are damped by about 1 °C; and years whose gaps cannot be reconstructed are flagged and replaced, with the reason recorded. The analysis also shows that timing matters. A half-hour shift leaves daily and annual totals unchanged, so it passes most quality checks, yet it moves solar gains between morning and afternoon. Assigning satellite values to the hour that contains them causes errors of 28–41 min, larger than any other timing uncertainty, and evaluating the solar geometry at the hour midpoint removes them. We recommend that users pay attention to the time convention of their radiation data and check the clear-day irradiance centroid against solar noon.

Gap-length checks have two blind spots. They cannot tell a station failure from an archive outage: before the ERA5 filling, the February 2021 outage cost every international station a year, at Madrid the year with its coldest event. ERA5 keeps such years with few modeled hours (0.1% of temperatures, at most 5% of any year), marked in the provenance file, although its 25-km grid damps an extreme that falls entirely inside a long gap by about 1 °C. Gap lengths also miss stations that report only every few hours, whose years warm daily minima and change which heat waves are found; such years are flagged and kept out of event detection. Finally, replaced years are not random: outages can coincide with storms, so an extreme event in a replaced year is lost to the AMYs and to any reference year built from them. The manifest lists every replaced year and the reason, so users can check them against known events.

Moreover, errors in the source data carry into the AMYs. The method does not adjust the satellite irradiance, so its positive bias against USCRN remains; site adaptation with local measurements would reduce it. The longwave radiation inherits the Clark–Allen correlation used by EnergyPlus, which reads about 9 $W/m^2$ high, mostly in clear skies; recalibrating it would reduce this bias but no longer match EnergyPlus. Coverage also varies by region: precipitable water, aerosol optical depth, albedo and the cloud-type filling of sky cover are available only where the NSRDB is used (the Americas south of 60°N), and stations farther north, such as Anchorage and Fairbanks, receive PVGIS-ERA5 radiation and are flagged. In addition, the stations were chosen to represent a range of climates, and validation on an expanded dataset is under way. The effect of the timing correction on building loads, such as solar gains on east- and west-facing façades and peak cooling, was not simulated. Ground validation outside the Americas, for example at Baseline Surface Radiation Network stations, and building simulations of the timing correction are the next steps in this work.

## 5. Conclusions

We have presented and validated an open method that turns a NOAA station number into up to fifteen quality-controlled, extreme-preserving AMY weather files. It places each radiation value at the midpoint of its EPW hour, fills gaps with documented and flagged methods (including bias-corrected ERA5 for gaps longer than 12 h and satellite cloud type for long sky-cover gaps), recognizes clear-sky aviation reports, and replaces years that remain too incomplete while flagging those observed only every few hours. Validation at twenty stations on five continents shows irradiance timed within minutes of ground measurements at ten U.S. Climate Reference Network sites, unbiased gap filling with quantified errors, fifteen usable years at every station and design temperatures within 0.1–0.5 °C (mean absolute difference) of published ASHRAE values, except for the 50-year minimum. These AMYs are therefore a reliable source for typical and representative years with embedded extremes, and the method makes them available for any NOAA station with sufficient observational and irradiance coverage.

## Code and data availability

The method is implemented in the amy_sourcing module of the RMY repository (https://github.com/Nadatarkhan/RMY), with an end-to-end Google Colab notebook (https://github.com/Nadatarkhan/RMY/blob/main/examples/RMY_End_to_End_Colab.ipynb). All inputs are public: NOAA ISD on the AWS Open Data Registry, the NSRDB through NREL’s download service or its AWS archive, PVGIS 5.3, USCRN hourly data from NOAA NCEI, SURFRAD measurements from NOAA’s Global Monitoring Laboratory, and ERA5 from the NSF NCAR Research Data Archive.

## Acknowledgements

This work was funded by Daikin.

## Appendix A. Validation stations

**Table A1.** Validation stations: NOAA station number (USAF/WMO and WBAN), radiation source and years used (fifteen at every station).

| Station | NOAA station | Radiation | Years used | Years replaced |
|---|---|---|---|---|
| Boston | 72509014739 | NSRDB | 2010–2024 | – |
| Chicago | 72530094846 | NSRDB | 2010–2024 | – |
| Washington Dulles | 72403093738 | NSRDB | 2010–2024 | – |
| Las Vegas, NM | 72367723054 | NSRDB | 2010–2024 | – |
| Los Angeles | 72295023174 | NSRDB | 2010–2024 | – |
| Phoenix | 72278023183 | NSRDB | 2010–2024 | – |
| San Francisco | 72494023234 | NSRDB | 2010–2024 | – |
| Seattle | 72793024233 | NSRDB | 2010–2024 | – |
| New York | 74486094789 | NSRDB | 2010–2024 | – |
| Houston | 72243012960 | NSRDB | 2010–2024 | – |
| London | 03772099999 | PVGIS | 2009–2023 | – |
| Paris | 07157099999 | PVGIS | 2009–2023 | – |
| Madrid | 08221099999 | PVGIS | 2009–2023 | – |
| Cairo | 62366099999 | PVGIS | 2009–2023 | – |
| Nairobi | 63740099999 | PVGIS | 2007–2023 (15 of 17) | 2019, 2021 |
| Dubai | 41194099999 | PVGIS | 2009–2023 | – |
| Beijing | 54511099999 | PVGIS | 2009–2023 | – |
| Tokyo | 47671099999 | PVGIS | 2009–2023 | – |
| Singapore | 48698099999 | PVGIS | 2009–2023 | – |
| Sydney | 94767099999 | PVGIS | 2009–2023 | – |